\documentclass[aps,prl,reprint,amsmath,amssymb,floatfix]{revtex4-2}
\usepackage{graphicx,microtype,tikz}
\usetikzlibrary{arrows.meta}
\usepackage[colorlinks=true,allcolors=blue!50!black]{hyperref}
\newcommand{\dd}{\,\mathrm d}
\newcommand{\capD}{\operatorname{cap}}
\definecolor{paperblue}{RGB}{0,72,153}
\newcommand{\lead}[1]{\emph{\color{paperblue}#1.---}}
\definecolor{navy}{HTML}{17344F}
\definecolor{wallblue}{HTML}{2365A0}
\definecolor{wallred}{HTML}{B72D36}
\definecolor{outer}{HTML}{B64A0D}
\begin{document}
\title{Logarithmic Corner Corrections in a Two-Dimensional Coulomb Gas}
\author{Tingfei Li}
\email{tfli@hbu.edu.cn}
\affiliation{College of Physics Science and Technology, Hebei University, Baoding, 071002, China}
\affiliation{Hebei Key Laboratory of High-precision Computation and Application of Quantum Field Theory, Baoding, 071002, China}
\affiliation{Hebei Research Center of the Basic Discipline for Computational Physics, Baoding, 071002, China}
\begin{abstract}
We study the corner contribution to the log partition function of a planar Coulomb gas
of $N$ particles confined to a convex polygon by hard walls, with no external field. At inverse temperature $\beta=2$,
Johansson and Viklund~\cite{JV2026} proved that the coefficient of $\log N$ in the
difference of log partition functions between a polygon and a disk of
equal logarithmic capacity depends only on the interior corner angles.
To study other temperatures, we split the interaction exactly into an
interaction between charges projected onto the boundary and a bulk
interaction governed by the Dirichlet Green function. Assuming that
the two contributions to the corner coefficient can be evaluated
separately, we approximate the wall charge fluctuations as Gaussian
and describe the bulk response using a local pressure approximation.
The resulting approximation gives a screening threshold at $\beta=4$.
For $\beta<4$, particles in the bulk screen the contribution of the
exterior angles, while for $\beta>4$ the exterior angles also enter
the coefficient. The approximation recovers the exact corner law at
$\beta=2$. The formula for $\beta\ne 2$ still requires independent
analytical verification.
\end{abstract}
\maketitle

\lead{Introduction}
Kac's drum problem asks what the spectrum of the Dirichlet Laplacian
reveals about a domain~\cite{Kac1966}. Domains with identical
spectra can have different shapes~\cite{GWW1992}, but the heat
trace retains specific boundary information. For a particle of mass
$m_{\rm p}$ in a simple polygon $D$, take $\hbar^2/(2m_{\rm p})=1$.
Its energies $E_j$ are the eigenvalues of $-\Delta$ with the wave
function zero on $\partial D$. As the heat time $\tau\to0^+$, the
heat trace has the expansion~\cite{BergSrisatkunarajah1988,MazzeoRowlett2015,NursultanovPolygon}
\begin{equation}
 \sum_j e^{-\tau E_j}=\frac{|D|}{4\pi\tau}
 -\frac{|\partial D|}{8\sqrt{\pi\tau}}
 +\frac{1}{24}\sum_i(\alpha_i^{-1}-\alpha_i)+o(1).
 \label{eq:heat}
\end{equation}
The first two terms measure the area $|D|$ and perimeter $|\partial D|$. The third is a sum over
the interior openings $\pi\alpha_i$, $0<\alpha_i<2$. At vertex $i$ the
opening outside the polygon is $\pi\gamma_i$ with $\gamma_i=2-\alpha_i$.

Geometry also leaves a thermodynamic signature. In two-dimensional
critical systems the conformal anomaly fixes a finite-size term in
the free energy of a strip~\cite{BCN1986,cr51}. A corner contributes
on every length scale between a microscopic cutoff and the system
size, giving the logarithm found by Cardy and Peschel~\cite{cr75}.
Corners also contribute logarithmic terms to the entanglement entropy
of holographic conformal field theories (CFTs)~\cite{HirataTakayanagi2007,BuenoMyers2015,BuenoUniversality,BuenoTwist}, free scalar
fields~\cite{CasiniHuerta2007}, and quantum critical systems with
dynamical exponent $z=2$~\cite{FradkinMoore2006}.
For a free scalar field the same geometry enters through the
Laplacian determinant~\cite{AurellSalomonson1994,AldanaRowlettSector,AldanaKirstenRowlett}. We ask how the corner angles enter the thermodynamics of a
classical fluid with long-range interactions.

\begin{figure}[t]
 \centering
 \begin{tikzpicture}[x=\columnwidth,y=\columnwidth,text=navy,
    every node/.style={inner sep=0,font=\fontsize{9}{10}\selectfont}]
  \node[anchor=south west] at (0,.043)
    {\includegraphics[width=.44\columnwidth]{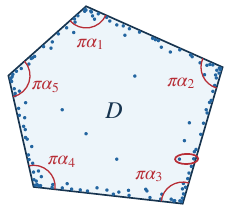}};
  \draw[navy!55,densely dashed,line width=.42pt]
    (.366,.148)--(.459,.156) (.366,.132)--(.459,.026);
  \filldraw[rounded corners=2.6pt,fill=wallblue!7,draw=wallblue!55,line width=.48pt]
    (.443,.187) rectangle (.998,.490);
  \node at (.7205,.430) {$\displaystyle
      \lim_{N\to\infty}\frac{\mathcal{F}_{N,\beta}(D)}{\log N}=
      \sum_i A_\beta(\alpha_i)$};
  \filldraw[rounded corners=1.8pt,fill=wallred!5,draw=wallred!34,line width=.4pt]
    (.454,.198) rectangle (.987,.371);
  \node at (.7205,.2845) {$
    \begin{aligned}
      A_\beta(\alpha)&=g(\alpha)/12\\
      &\mathrel{+}\tfrac{(\beta-4)^2}{8\beta}
      \left\{\begin{array}{@{}r@{\,}l@{}}
        -g(\alpha), & \beta\le4,\\
         g(\gamma), & \beta>4.
      \end{array}\right.
    \end{aligned}$};
  \draw[navy!54,rounded corners=2.3pt,line width=.47pt]
    (.459,.003) rectangle (.983,.165);
  \draw[navy!60,densely dashed,line width=.5pt] (.628,.110)--(.815,.1144);
  \fill[wallblue] (.628,.110) circle (2.75pt);
  \fill[wallblue] (.815,.1144) circle (2.75pt);
  \node[anchor=east] at (.600,.110) {$z_A$};
  \node[anchor=west] at (.843,.1144) {$z_B$};
  \node[font=\fontsize{10}{11}\selectfont] at (.721,.046)
      {$V_{AB}=-\log|z_A-z_B|$};
 \end{tikzpicture}
 \caption{\label{fig:hero}Hard-wall Coulomb gas in a pentagon with interior
 angles $\pi\alpha_i$ ($N=128$, $\beta=1$, Monte Carlo sample).
 The lower inset magnifies the circled pair $A,B$ and gives the potential
 common to all pairs. The upper inset shows the predicted corner
 correction $\mathcal F_{N,\beta}(D)$ to $\log Z$ relative to the
 unit disk at equal capacity [Eq.~\eqref{eq:shape}]. Each vertex
 contributes $A_\beta(\alpha)$ to the coefficient of $\log N$, with
 $g(\alpha)=(1-\alpha)^2/\alpha$ and $\gamma=2-\alpha$.}
\end{figure}
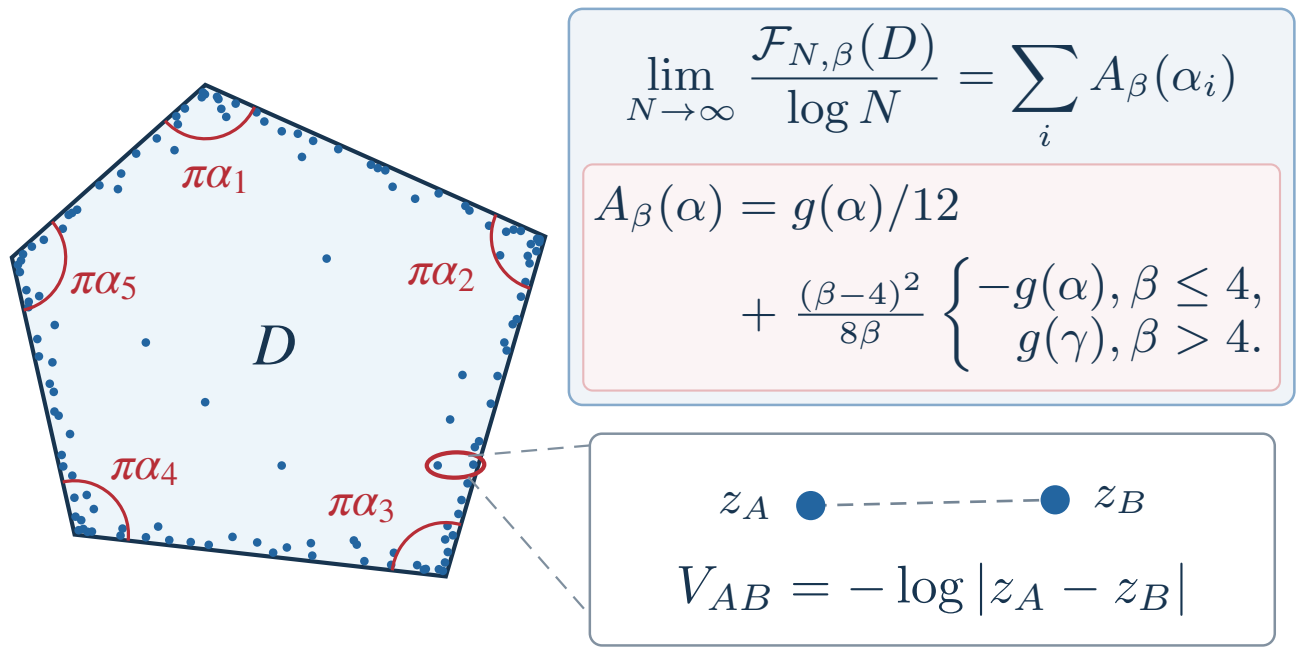

\lead{Model and the exact result at $\beta=2$}
Take $D$ to be convex and consider $N$ identical classical charges confined to it with no
external field (Fig.~\ref{fig:hero}). Each $z_i\in D$ is a particle
position in the complex plane and $\dd^2z_i$ is its area element.
Measuring all distances in a common
unit, we write the total interaction energy as
$V=-\sum_{i<j}\log|z_i-z_j|$. The configurational partition
function at inverse temperature $\beta>0$ is
\begin{equation}
 Z_{N,\beta}(D)=\frac{1}{N!}\int_{D^N}
 \prod_{i<j}|z_i-z_j|^\beta\prod_i\dd^2z_i .
 \label{eq:model}
\end{equation}
The zero-temperature problem of maximizing the product of pair
distances goes back to Fekete~\cite{Fekete1923,Pommerenke1965,Pommerenke1967,Pommerenke1969}.
Its geometric scale is the logarithmic capacity $\capD(D)$, the
large-$N$ limit of the maximal geometric mean of those
distances~\cite{Saff2010LogPotential}. Under dilation by a factor $b>0$, the area elements
in Eq.~\eqref{eq:model} supply $b^{2N}$ and the pair factors supply
$b^{\beta N(N-1)/2}$. The total exponent is
$P_N=2N+\beta N(N-1)/2$.
The unit disk $\mathbb D=\{z:|z|<1\}$ has capacity one and
$\capD(bD)=b\capD(D)$. With the sign convention of
$\log Z$, we define the scale-independent shape difference
\begin{equation}
 \mathcal{F}_{N,\beta}(D)=\log\frac{Z_{N,\beta}(D)}
 {\capD(D)^{P_N} Z_{N,\beta}(\mathbb D)} .
 \label{eq:shape}
\end{equation}

At $\beta=2$ the product in Eq.~\eqref{eq:model} is the squared modulus
of a Vandermonde determinant. Integrating the determinant and its complex conjugate gives
$Z_{N,2}(D)=\det[\int_D z^j\bar z^k\dd^2z]_{j,k=0}^{N-1}$,
the determinant of the area moments~\cite{Andreief1886,ForresterAndreief,Ginibre1965}.
Using the relation between these moments and the exterior conformal
map~\cite{Schiffer1981,BeckermannStylianopoulos2018}, Johansson and
Viklund proved for polygons~\cite{JV2026}
\begin{equation}
 \lim_{N\to\infty}\frac{\mathcal{F}_{N,2}(D)}{\log N}
 =-\frac16\sum_i g(\alpha_i),\qquad g(\alpha)=\frac{(1-\alpha)^2}{\alpha}.
 \label{eq:JV}
\end{equation}

For general $\beta$, the single-determinant formula is unavailable.
We instead use the concentration of charge at the wall as $N\to\infty$.

This concentration suggests a comparison with gases confined to
curves, such as Dyson's circular ensemble~\cite{Dyson1962}. Partition functions
at general coupling have been studied on smooth
contours~\cite{WiegmannZabrodin2022,CJ2025,JW2026} and
arcs~\cite{CJVArc}, and Ref.~\cite{JV2026} conjectured a corner law
for the curve ensemble. But a particle in Eq.~\eqref{eq:model} can
move inward. Even a layer of vanishing thickness gives each particle
an extra integration over depth.

We split the pair interaction exactly into an interaction between
charges projected onto the wall and an interior interaction governed
by the Dirichlet Green function. We assume that the statistical coupling
between wall charge fluctuations and particle depths contributes only
$o(\log N)$ to the shape difference, so we evaluate the two
contributions separately at this order. The range of scales local to
each vertex suggests that separated corners contribute additively.
Under these assumptions we study a single wedge, using a Gaussian
approximation for the wall fluctuations and a local pressure
approximation for the bulk response.

\lead{Prediction}
For a fixed convex polygon with separated vertices, we predict
$\mathcal{F}_{N,\beta}(D)=A_D\log N+o(\log N)$ as $N\to\infty$.
Here $A_D$ denotes the coefficient at fixed $\beta$, with its
temperature dependence implicit.
For general $\beta$ we assume that the corners contribute
additively at this order, $A_D=\sum_i A_\beta(\alpha_i)$.
The contribution of each vertex is
\begin{equation}
 A_\beta(\alpha)=\frac{g(\alpha)}{12}+
 \frac{(\beta-4)^2}{8\beta}
 \begin{cases}
  -g(\alpha),&0<\beta\le 4,\\
  \phantom{-}g(\gamma),&\beta>4 .
 \end{cases}
 \label{eq:answer}
\end{equation}
For $0<\beta\le4$, temperature changes only the prefactor of $g(\alpha)$. For $\beta>4$, the additional term $g(\gamma)$ changes the relative weights of corners with different openings.
The field of a charge on the wall extends to both sides, whereas the
mobile charges can screen it only from the inside. We show below how
this distinction generates the two branches. Equation~\eqref{eq:answer}
is a continuum prediction. The exact result~\eqref{eq:JV} tests it
without fixing any adjustable coefficient.

For a sharp convex tip, $g(\alpha)$ grows as $1/\alpha$, whereas
$g(\gamma)$ approaches $1/2$. This angle limit is taken after
$N\to\infty$ at fixed opening. We leave reentrant corners
($\alpha>1$) for future work.

\begin{figure*}[t]
 \centering
\begin{tikzpicture}[x=1pt,y=1pt,>=Stealth,
  every node/.style={font=\fontsize{9}{10}\selectfont,inner sep=1pt},
  text=navy,line join=round]
 \path[use as bounding box] (0,0) rectangle (508,122);
 \node[anchor=west] at (0,116) {(a) Physical corner};
 \node[anchor=west] at (174,116) {(b) Logarithmic radius};
 \node[anchor=west] at (355,116) {(c) Projection onto the wall};
 \begin{scope}[shift={(63,54)}]
  \fill[outer!8] (0,0) circle (47);
  \fill[wallblue!10] (0,0)--(-60:47) arc(-60:60:47)--cycle;
  \foreach \start/\stop/\colour in {-60/60/wallblue,60/300/outer}{
   \fill[\colour!34] (\start:22.571) arc(\start:\stop:22.571)
      --(\stop:32.57) arc(\stop:\start:32.57)--cycle;
  }
  \foreach \radius in {7.5,10.828,15.64,22.571,32.57,47}
   \draw[navy!52,line width=.33pt] (0,0) circle (\radius);
  \fill[navy!37] (0,0) circle (7.5);
  \draw[navy,line width=1.1pt] (60:53)--(0,0)--(-60:53);
  \draw[navy,-{Stealth[length=3.2pt]},line width=.55pt] (0,0)--(47,0);
  \node[anchor=west] at (48,0) {$R$};
  \node[text=navy,fill=white,fill opacity=.88,text opacity=1,inner sep=1.1pt] at (27,13) {$\pi\alpha$};
  \node[text=navy,fill=white,fill opacity=.88,text opacity=1,inner sep=1.1pt] at (-26,11) {$\pi\gamma$};
  \fill[navy] (0,0) circle (1.3);
  \draw[navy,thin] (-5,-5)--(-33,-36)--(-51,-36);
  \node at (-42,-43) {core};
  \node at (31,44) {$1$};
  \node at (31,-44) {$2$};
 \end{scope}
 \draw[navy,-{Stealth[length=4pt]},line width=.65pt] (128,54)--(162,54);
 \node at (145,65) {$\xi=\log r$};
 \begin{scope}[shift={(181,24)}]
  \fill[outer!8] (0,26) rectangle (135,78);
  \fill[wallblue!10] (0,0) rectangle (135,26);
  \fill[outer!34] (81,26) rectangle (108,78);
  \fill[wallblue!34] (81,0) rectangle (108,26);
  \foreach \x in {0,27,54,81,108,135}
   \draw[navy!55,line width=.38pt] (\x,0)--(\x,78);
  \foreach \y/\ray in {0/2,26/1,78/2}{
   \draw[navy,line width=.87pt] (0,\y)--(135,\y);
   \node at (-6,\y) {$\ray$};
  }
  \node[text=navy,fill=wallblue!10,inner sep=2pt] at (40,13) {Interior};
  \node[text=navy,fill=outer!8,inner sep=2pt] at (40,52) {Exterior};
  \foreach \y/\h/\angle/\colour in {0/26/\alpha/wallblue,26/52/\gamma/outer}{
   \draw[\colour,{Stealth[length=2.9pt]}-{Stealth[length=2.9pt]},line width=.5pt]
    (140,\y+.8)--(140,\y+\h-.8);
   \node[anchor=west,text=\colour] at (143,\y+\h/2) {$\pi\angle$};
  }
  \draw[navy,{Stealth[length=3pt]}-{Stealth[length=3pt]},line width=.55pt]
     (0,-7)--(135,-7);
  \node at (67.5,-17) {$\log(R/r_{\min})\simeq\gamma\log N$};
 \end{scope}
 \begin{scope}[shift={(430,44)}]
  \fill[wallblue!7] (-71,0) rectangle (71,58);
  \draw[navy!60,densely dashed,thin] (0,0)--(0,36);
  \draw[wallblue!70,thin] (0,36)--(-64,0) (0,36)--(-32,0)
    (0,36)--(32,0) (0,36)--(64,0);
  \fill[wallblue] (0,36) circle (2.5);
  \node at (0,45) {$z$};
  \node[fill=wallblue!7] at (6,15) {$d$};
  \node[anchor=west,text=wallblue] at (-67,47) {$D$};
  \fill[wallblue!26] (-71,0) -- plot[domain=-71:71,samples=80]
    (\x,{-26/(1+(\x/36)^2)}) -- (71,0)--cycle;
  \draw[wallblue,line width=.9pt] plot[domain=-71:71,samples=80]
    (\x,{-26/(1+(\x/36)^2)});
  \draw[navy,-{Stealth[length=4pt]},line width=.9pt] (-72,0)--(73,0);
  \node[anchor=south] at (67,2) {$s$};
  \node at (0,-7) {$0$};
  \node[text=wallblue] at (0,-35) {$\mathrm d\omega_z/\mathrm ds$};
 \end{scope}
\end{tikzpicture}
 \caption{\label{fig:scales}From particles to a continuum near one
 vertex. (a) Concentric shells have a common radius ratio. The distance
 $r$ from the tip ranges from the core radius $r_{\min}$ to a fixed
 outer radius $R$.  The equilibrium measure assigns $O(1)$ particles to the core.
 (b) In $\xi=\log r$ the highlighted shell becomes a strip segment.
 The interior (blue) and exterior (orange) share edges 1 and 2.
 The two copies of edge 2 are identified. (c) A particle a distance $d$ from a straight wall projects to
 a distribution of width $O(d)$. The shaded profile is the harmonic
 measure $\mathrm d\omega_z/\mathrm ds$ per unit arclength. On
 this straight wall the coordinate $s$ is signed arclength from the
 foot of the perpendicular.}
\end{figure*}
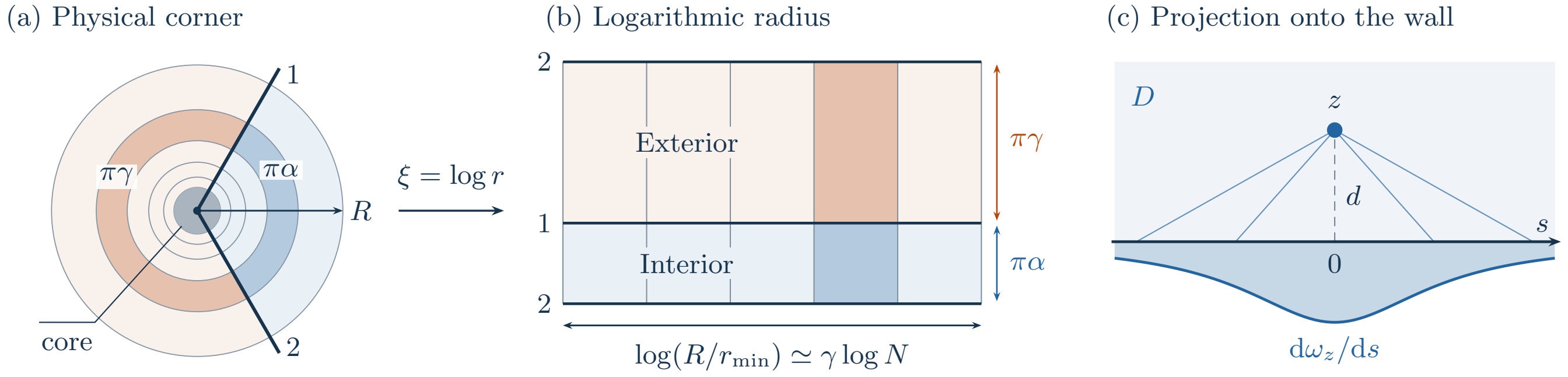

\lead{Equilibrium charge and local spacing}
A two-dimensional gas in a confining potential can form a droplet
of nonzero area~\cite{cr05,HedenmalmMakarov2013,cr76,cr77,cr78}. Its free-energy expansion has been studied for general confining potentials~\cite{SandierSerfatyPlanar,ZabrodinWiegmannPlanar} and evaluated for radial determinantal gases~\cite{ByunKangSeoRadial}.
A hard wall can then intersect the droplet and carry part of its
charge~\cite{cr04,AmeurKS2020,Seo2021}. For radial hard walls, both the counting fluctuations~\cite{ACCLHardEdge,ACCLMultiEdge} and the local correlation kernel~\cite{ACCHardWall} are known. Precise gap asymptotics are also available for excluded annuli~\cite{CharlierAnnuli}. In our gas there is no
confining field in the interior. As $N\to\infty$, the empirical particle measure $N^{-1}\sum_i\delta_{z_i}$ converges to the boundary equilibrium measure~\cite{BloomLevenbergWielonsky2015},
although individual particles can move into the interior. We measure wall charge fluctuations relative to this equilibrium distribution.

We rescale $D$ to unit capacity using Eq.~\eqref{eq:shape}.
The normalized equilibrium measure $\mu_D$ is harmonic measure
seen from infinity~\cite{Saff2010LogPotential,GarnettMarshall2005}.
It minimizes the logarithmic energy of a unit charge on
$\overline D$. To compute it, map the exterior of $\mathbb D$
conformally onto the exterior of $D$, fixing infinity. At the
image $s$ of $e^{i\theta}$ the arclength element is
$\dd l=h(s)\dd\theta$, where $h(s)=\dd l/\dd\theta$ measures
local stretching. Equal intervals of $\theta$ carry equal
equilibrium charge, $\dd\mu_D=\dd\theta/(2\pi)$.
Thus $\dd\mu_D=\dd l/(2\pi h)$ and the local particle spacing is
$\ell=(N\dd\mu_D/\dd l)^{-1}=2\pi h/N$. We measure the depth $d=\operatorname{dist}(z,\partial D)$ in units of $\ell$.

\lead{Exact wall and bulk decomposition}
To separate the exterior field from the interior response, replace a particle
at $z$ by the unit charge distribution $\omega_z$ on $\partial D$
that produces exactly the same exterior potential. This is the harmonic
measure seen from $z$. This projection, called balayage, also describes charge displaced by a hole in a planar gas~\cite{AdhikariReddyGinibre,CharlierHoleBalayage}. Its behavior near a corner depends on the opening angle~\cite{CharlierLenellsCorner}.
The field left over inside $D$ has zero potential on the wall.
Its potential is the Dirichlet Green function $G_D(z,w)$, which
solves $-\Delta_w G_D(z,w)=2\pi\delta^{(2)}(w-z)$ in $D$ with
$G_D(z,s)=0$ for $s\in\partial D$. Here $\delta^{(2)}$ is the
two-dimensional Dirac delta. On an open edge with outward unit
normal $n_s$, the projected charge density is
$\dd\omega_z/\dd l=-\partial_{n_s}G_D(z,s)/(2\pi)$~\cite{GarnettMarshall2005}.
For distinct positions $z,w\in D$ we therefore have
\begin{equation}
 -\log|z-w|=\underbrace{\mathcal Q_D(\omega_z,\omega_w)}_{\text{wall}}
             +\underbrace{G_D(z,w)}_{\text{bulk}} .
 \label{eq:pair}
\end{equation}
Here $\mathcal Q_D$ integrates the same pair potential
$-\log|s-s'|$ against the two boundary distributions, i.e.,
$\mathcal Q_D(\omega_z,\omega_w)=-\iint_{\partial D\times\partial D}
\log|s-s'|\,\omega_z(\dd s)\omega_w(\dd s')$.
The same formula applies to signed charges. Here $s,s'$ are
wall points and $|s-s'|$ is their straight-line distance.

To obtain the wall energy of the full gas, we sum the projected charge distributions before evaluating the quadratic form $\mathcal Q_D$. For $N$ particles the projected charge
relative to equilibrium is
$\sigma=\sum_i\omega_{z_i}-N\mu_D$. Since each projection has unit
mass, $\sigma(\partial D)=0$. The equilibrium background produces zero potential at unit capacity.
The wall energy $\mathcal Q_D(\sigma,\sigma)/2$ includes each
projection's interaction with itself,
$\mathcal Q_D(\omega_z,\omega_z)=-\log r_D(z)$. Removing these diagonal terms
gives the exact identity
\begin{equation}
 V=\frac12\mathcal Q_D(\sigma,\sigma)+\sum_{i<j}G_D(z_i,z_j)
 +\frac12\sum_i\log r_D(z_i),
 \label{eq:energy}
\end{equation}
where the conformal radius is fixed by
$\log r_D(z)=\lim_{w\to z}[G_D(z,w)+\log|z-w|]$.
The last term is the self-energy correction. Together with the
area available to a particle, it gives
$r_D^{-\beta/2}\dd^2z=r_D^{\lambda_\beta}\dd\nu$, where
$\lambda_\beta=2-\beta/2$.
Here $\dd\nu=\dd^2z/r_D^2$ counts area in units of the local
conformal radius squared. Near a straight edge $r_D\simeq2d$.
The area and self-energy powers balance when $\lambda_\beta=0$, at $\beta=4$.

For a particle away from the wall the
projection $\omega_z$ tells us how to average the local stretching
over the boundary. The harmonic average
$H(z)=\int_{\partial D}\log h\,\dd\omega_z$ extends $\log h$
into the gas. Then $S(z)=\log[Nr_D(z)]-H(z)$
is the log depth, equal to $\log(d/\ell)+\log(4\pi)+o(1)$ near
a smooth edge. Since $\int\log h\,\dd\mu_D=0$ at unit capacity,
$\sum_i H(z_i)=\int\log h\,\dd\sigma$. Collecting the factors
fixed by $\sigma$ into the wall weight $\mathcal W_D(\sigma)$,
we obtain from Eq.~\eqref{eq:model}
\begin{align}
 Z_{N,\beta}(D)&=\frac{N^{-N\lambda_\beta}}{N!}\int_{D^N}
 \mathcal W_D(\sigma)\,e^{-\beta\sum_{i<j}G_D(z_i,z_j)}
 \notag\\[-2pt]
 &\hspace{49pt}\times\prod_i e^{\lambda_\beta S(z_i)}\dd\nu(z_i),
 \label{eq:joint}\\
 \log\mathcal W_D(\sigma)&=-\frac{\beta}{2}\mathcal Q_D(\sigma,\sigma)
 +\lambda_\beta\int_{\partial D}\log h\,\dd\sigma .
 \label{eq:wall}
\end{align}
Equations~\eqref{eq:pair}--\eqref{eq:wall} are exact. The wall weight $\mathcal W_D(\sigma)$ depends on the projected charge,
while the Green interaction and depth weights depend on the particle
positions in the bulk. The same positions determine $\sigma$, so the
bulk integral at fixed wall charge generally depends on that charge.

\lead{The large-$N$ approximation}
Separating the wall and depth integrals requires a statistical
assumption. The projected potential is harmonic inside $D$, and the
residual Green potential vanishes on the wall, so their field energies
have no cross term. Their statistical weights remain coupled: fixing a
wall charge fluctuation constrains the depth configurations available to
the gas. We evaluate the depth integral at the equilibrium spacing,
neglecting its dependence on the fluctuating wall modes. This gives the
corner coefficient only if the omitted dependence changes the polygon--disk
log partition function difference by $o(\log N)$.
Screening constrains charge correlations~\cite{MartinYalcin1980,Lebowitz1983,Martin1988,Jancovici1995}
and finite-size effects in conducting fluids~\cite{JT1996,FJT1996,TorresTellezFinite,SamajJancoviciDensity}.
A boundary correlation consistent with these constraints could still modify the coefficient.

At distance $r$ along either edge from a convex vertex, the exterior
wedge map gives $\ell(r)\propto N^{-1}r^{1-1/\gamma}$, with
$1-1/\gamma=(1-\alpha)/(2-\alpha)>0$~\cite{Lehman1957,Pommerenke1992}.
The equilibrium spacing therefore decreases toward the tip, whereas a
smooth wall has finite equilibrium charge density. A shell of radius
$r$ and width of order $r$ contains order $Nr^{1/\gamma}$ particles.
From the core radius $r_{\min}\asymp N^{-\gamma}$ to a fixed outer
radius, each vertex has its own logarithmic range of shells with the
same opening. A fixed excess per logarithmic shell then gives a term
proportional to $\log N$. For separated vertices these shells lie in
disjoint neighborhoods. We assume that correlations between neighborhoods
contribute only $o(\log N)$ to the shape difference. With this additivity assumption, it suffices to
evaluate both integrals for a single wedge:
\begin{equation}
 A_\beta(\alpha)=A^\parallel_\beta(\alpha)+A^\perp_\beta(\alpha).
 \label{eq:split}
\end{equation}
The two terms correspond directly to the factors in
Eq.~\eqref{eq:joint}. For $A^\parallel_\beta$ we integrate
$\mathcal W_D$ over the long-wavelength fluctuations of $\sigma$.
For $A^\perp_\beta$ we keep the Green interaction and integrate
over particle depths with weight $e^{\lambda_\beta S}\dd\nu$.

\lead{Wall charge fluctuations}
On the two edges we expand the projected charge per unit
$\xi=\log r$ in real Fourier modes. We retain a finite set of long
wavelengths and remove the constant mode that changes the total
charge. The two edges can still exchange charge at fixed total.
We approximate the measure induced by the particle positions
on these modes by a flat measure, keeping the explicit wall
weight from Eq.~\eqref{eq:wall}. Writing $\mathrm d_{\rm cut}\sigma$ for the product measure on the retained real mode amplitudes, we obtain
\begin{equation}
 Z_\parallel^{\rm eff}(D)=\int\mathcal W_D(\sigma)\,\mathrm d_{\rm cut}\sigma .
 \label{eq:gaussian}
\end{equation}
To evaluate Eq.~\eqref{eq:gaussian}, we need the electrostatic cost
of each wall charge mode. In $\xi=\log r$, the two sides of the corner
become strips of widths $\pi\alpha$ and $\pi\gamma$
[Fig.~\ref{fig:scales}(b)]. For each Fourier mode we prescribe the
potential on the two rays and solve Laplace's equation in both strips.
In strip coordinates, the sum of the outward normal derivatives gives $2\pi$ times the charge per unit $\xi$ on each ray. This determines the quadratic energy used in the Gaussian integral.

We compare the result with a straight wall using the same modes and
cutoff. The product of the Gaussian fluctuation integrals gives a
determinant ratio. Its logarithm grows with the strip length
$L=\gamma\log N+O(1)$, giving the first term below. The linear
coupling to $\log h$ in Eq.~\eqref{eq:wall} shifts the mean charge.
Completing the square gives the second term, whose angular dependence
comes from $h\propto r^{1-1/\gamma}$.
\begin{equation}
 A^\parallel_\beta(\alpha)=
 \underbrace{\frac{g(\alpha)}{12}}_{\text{fluctuations}}
 +\underbrace{\frac{\lambda_\beta^2}{2\beta}g(\gamma)}_{\text{shift of the mean}} .
 \label{eq:parallel}
\end{equation}
At $\beta=2$ the wall term is positive, while the exact total coefficient in Eq.~\eqref{eq:JV} is negative. The sign therefore depends on the bulk contribution.

\lead{Screening by particles in the bulk}
The bulk corner term is set by how rapidly the potential rises away
from the wall. In Eq.~\eqref{eq:joint}, the depth weight of a
particle at $z$ is $e^{\lambda_\beta S(z)}$, while the Green
field suppresses its weight by $e^{-\beta\phi_{\rm bulk}(z)}$.
The bare activity is $a_0(z)=e^{\mu_0+\lambda_\beta S(z)}$, where
$e^{\mu_0}$ sets the reference activity. Including the Green field gives
the local activity $a(z)=a_0(z)e^{-\beta\phi_{\rm bulk}(z)}$ for adding a particle.
Beyond the microscopic layer, let $P(u)$ be the log grand partition function per unit $\nu$ of a locally uniform gas at log activity $u=\log a$. Its derivative is the density $n$ per unit $\nu$ that generates the field,
\begin{equation}
 \begin{aligned}
 n(z)&=P'\!\left(\mu_0+\lambda_\beta S(z)-\beta\phi_{\rm bulk}(z)\right),\\
 \phi_{\rm bulk}(z)&=\int_D G_D(z,w)n(w)\dd\nu(w).
 \end{aligned}
 \label{eq:normal}
\end{equation}

For a straight wall write $q=\log(d/\ell)$ and denote the bulk potential by $\phi_{\rm flat}(q)$. We assume that $P'$ increases continuously and strictly from zero to infinity. For $\beta<4$,
$\lambda_\beta=2-\beta/2>0$: the bare log activity grows as
$\lambda_\beta q$, and the self-consistent field cancels this growth.
For $\beta\ge4$ the bare activity no longer grows, and the limiting
field slope vanishes. Within the pressure approximation,
\begin{equation}
 \lim_{q\to\infty}\beta\phi_{\rm flat}'(q)=(\lambda_\beta)_+,
 \qquad a_+=\max(a,0).
 \label{eq:slope}
\end{equation}

In the wedge we evaluate this profile at the local depth
$q=S(z)-\log(4\pi)$. Only the field energy
$\frac{\beta}{4\pi}\int_D|\nabla\phi_{\rm bulk}|^2\dd^2z$
contributes at logarithmic order in this approximation. It is quadratic
in the slope, and subtracting the straight-wall value gives
\begin{equation}
 A_\beta^\perp(\alpha)=-\frac{(\lambda_\beta)_+^2}{2\beta}
 [g(\alpha)+g(\gamma)] .
 \label{eq:perp}
\end{equation}
Thus for $\beta<4$ the bulk cancels the exterior-angle term in
Eq.~\eqref{eq:parallel}. For $\beta\ge4$ the bulk contribution
vanishes.

\begin{figure}[t]
 \centering
 \includegraphics[width=\columnwidth]{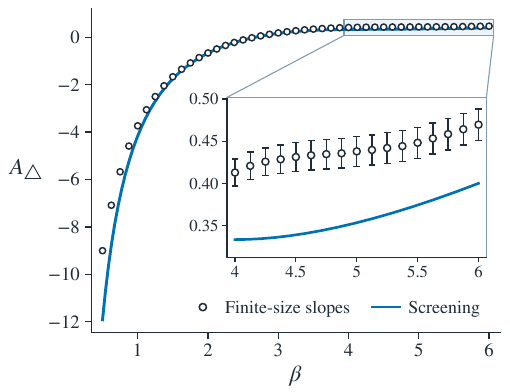}
 \caption{\label{fig:triangle}Logarithmic corner coefficient
 $A_\triangle=A_{D_E}$ of the equilateral triangle $D_E$ relative to the
 unit disk as a function of inverse temperature $\beta$.
 Circles show slopes of $\mathcal{F}_{N,\beta}(D_E)$ against $\log N$
 for $N=32,64,128,196,256$.
 The point at $\beta=2$ uses the exact determinant. The blue line
 gives $A_\triangle=3A_\beta(1/3)$ from Eq.~\eqref{eq:answer}.
 The inset enlarges $4\le\beta\le6$ so that the error bars
 (one statistical standard error) are visible.}
\end{figure}

\lead{Numerical results for the equilateral triangle}
We compare the prediction with finite-size data for the
equilateral triangle $D_E$. The observable in
Fig.~\ref{fig:triangle} is the slope of $\mathcal F_{N,\beta}(D_E)$
against $\log N$ over the available particle numbers. Its
large-$N$ limit is predicted to be $A_\triangle=A_{D_E}$.
For $\beta\le4$, the three corners in Eq.~\eqref{eq:answer}
give $A_\triangle=1/3-(\beta-4)^2/(2\beta)$. For $\beta>4$,
the exterior angles give $A_\triangle=1/3+(\beta-4)^2/(10\beta)$.
The predicted coefficient increases on both sides of four, with
a horizontal tangent at the threshold.

For each $N$, the area-moment determinant gives an exact anchor
$\mathcal F_{N,2}(D_E)$. Replica-exchange Monte Carlo~\cite{cr93,replica}
samples the mean interaction energy of the unit-capacity triangle and
disk on a temperature ladder. Starting at $\beta=2$, we integrate
$\partial_\beta\mathcal F_{N,\beta}(D_E)
=\langle V\rangle_{\beta,\mathbb D}-\langle V\rangle_{\beta,D_E}$
by the trapezoidal rule along the ladder, toward smaller $\beta$ for
higher temperatures and larger $\beta$ for lower temperatures. At $\beta=2$ the finite-size
slope is close to the exact limit $-2/3$.
Above $\beta=4$ the slopes continue to rise as predicted, but they
lie systematically above the screening curve (inset). The discrepancy
exceeds the statistical errors and depends on the sizes included in
the fit, leaving the limiting coefficient unresolved.

\lead{A determinant test at even coupling}
Equation~\eqref{eq:answer} predicts that $A_D$ and its first derivative
are continuous at $\beta=4$, but that its second derivative with respect to $\beta$ jumps by
\begin{equation}
 A_D''(4^+)-A_D''(4^-)
 =\frac{1}{16}\sum_i\bigl[g(\alpha_i)+g(\gamma_i)\bigr].
 \label{eq:curvature}
\end{equation}
An independent consistency check would be to extend the determinant
method of Johansson and Viklund~\cite{JV2026} to even $\beta=2m$ with $m$ a positive integer.
Expanding the weight $|\det[z_i^{j-1}]|^{2m}$ gives an exact sum of
products of area moments. Related Vandermonde expansions yield exact finite-size results for the one-component plasma at even coupling~\cite{TellezForresterFinite,TellezForresterPowers,SalazarTellezSphere}. Controlling its large-$N$ asymptotics at
$\beta=4$ would test the threshold value $A_4(\alpha)=g(\alpha)/12$. At
$\beta=6$ it would test the exterior contribution $g(\gamma)/12$.
To establish the jump itself one would need the one-sided quadratic
terms in $A_D(\beta)$ as $\beta\to4$, after taking $N\to\infty$.
Values at isolated even $\beta$ do not fix those terms.

\lead{Discussion and outlook}
A field-theoretic approach starts from an exact rewriting at fixed $N$.
Let $\langle\cdot\rangle_0$ denote expectation in the auxiliary Gaussian field with fixed zero mode and logarithmic covariance $-\beta\log|z-w|$ up to a common constant. Wick contraction of its normal-ordered vertex operators gives
$\langle\prod_j {:}e^{i\phi(z_j)}{:}\rangle_0
=\prod_{i<j}|z_i-z_j|^\beta$. Integrating the vertex positions
over $D$ with the factor $1/N!$ gives Eq.~\eqref{eq:model}. If the stress of a single conformal
vacuum sector is transmitted to the hard wall~\cite{cr89,cr42}, the resulting prediction is
\begin{equation}
 A_\beta^{\rm CFT}(\alpha)=
 \left[\frac1{12}-\frac{(\beta-4)^2}{8\beta}\right]g(\alpha).
 \label{eq:single-sector}
\end{equation}
This agrees with Eq.~\eqref{eq:answer} up to $\beta=4$. For $\beta>4$ it
predicts a decreasing coefficient for the equilateral triangle, whereas
the available finite-size slopes increase. Deriving the boundary
condition and the contributing conformal sectors from the microscopic
partition function remains an open route to the corner law.

Surface charge correlations have been studied for Coulomb fluids near
planar walls in two and three dimensions~\cite{Jancovici1982Plane} and near a circular boundary~\cite{JancoviciDisc}.
Macroscopic electrostatics relates these fluctuations to the response
of the conductor~\cite{Jancovici1995}. The electrostatic
split in Eq.~\eqref{eq:pair} also extends to three dimensions: for the
pair potential $1/r$, projecting a charge onto the surface by harmonic
measure leaves the interior Dirichlet Green potential. This gives a
starting point for studying edges and vertices of a polyhedral container.
Their free-energy contributions require a new calculation, since the
balance giving $\lambda_\beta=2-\beta/2$ relies on the logarithmic
interaction in two dimensions.

Returning to the planar gas, at $\beta=6$ the finite-size triangle slope is
$0.4696\pm0.0187$ (one statistical standard error), compared with the
screening prediction $0.4000$. Whether numerical systematics such as
finite-size extrapolation account for this gap, or the continuum
approximation misses a contribution to the limiting coefficient,
remains open. Larger systems and an independent analytic determination
at $\beta=6$ would help distinguish these possibilities.

\begin{acknowledgments}
The author thanks Professor Ye Yuan and Xingpao Suo for helpful discussions. This work was supported by the National Natural Science Foundation of China (Grant No.~12605129).
The author used OpenAI Codex to assist with manuscript preparation and figure assembly and takes full responsibility for the content of this work.
\end{acknowledgments}

\lead{Data Availability}
The source archive includes the replica-exchange Monte Carlo estimates of the equilateral-triangle corner coefficient, their standard errors, and the plotting script for Fig.~\ref{fig:triangle}.

\bibliographystyle{apsrev4-2}
\bibliography{main_refs}
\end{document}